\documentclass[aip,reprint,amsmath,amssymb,floatfix,nofootinbib,nobalancelastpage]{revtex4-2}

\usepackage{graphicx}
\usepackage{siunitx}
\usepackage{placeins}   

\newcommand{\Vdp}{V_{d}^{+}}
\newcommand{\taup}{\tau_{p}^{+}}
\newcommand{\Rey}{\mathrm{Re}}
\newcommand{\Deff}{D_{\mathrm{eff}}}
\newcommand{\Vdrift}{V_{\mathrm{drift}}}
\newcommand{\Vtp}{V_{\mathrm{tp}}}
\newcommand{\utau}{u_{\tau}}
\newcommand{\yp}{y^{+}}
\newcommand{\Sct}{\mathit{Sc}_{t}}
\newcommand{\HD}{H/D}
\newcommand{\ypk}{\yp_{\mathrm{pk}}}

\begin{document}

\title{Eulerian--Eulerian Modelling of Particle Deposition in a Turbulent Radial Wall Jet}

\author{Deep Narayan Singh Baudh}
\affiliation{Department of Aerospace Engineering, Indian Institute of Technology Bombay,
Powai, Mumbai 400076, India}

\author{Y.~S.~Mayya}
\affiliation{Department of Chemical Engineering, Indian Institute of Technology Bombay,
Powai, Mumbai 400076, India}

\author{S.~Ravichandran}
\affiliation{Centre for Climate Studies, Indian Institute of Technology Bombay,
Powai, Mumbai 400076, India}

\author{Krishnendu Sinha}
\email{krish@aero.iitb.ac.in}
\affiliation{Department of Aerospace Engineering, Indian Institute of Technology Bombay,
Powai, Mumbai 400076, India}

\date{\today}

\begin{abstract}

Particle deposition from turbulent flow onto walls is well understood in channels, pipes and
ducts. The deposition rate is governed by diffusion, impaction, turbophoresis and inertial
effects. Radially expanding wall jets and impinging jets are far less explored, and mostly
studied at low Reynolds number, where the flow is laminar and deposition is
diffusion-dominated. At turbulent Reynolds number, impinging-jet experiments ($\Rey=10^{4}$),
with the nozzle-to-plate distance $H$ twice the diameter $D$ ($\HD=2$), show an annular
deposition ring, with peak deposition in the ensuing radial wall-jet region. We study the
self-similar region of a wall jet at matching experimental conditions using the
Eulerian--Eulerian framework. The mean flow and turbulence fields, obtained from a
Reynolds-averaged Navier--Stokes solution, are coupled with a convection--diffusion equation
for the particle phase. The equation is solved numerically with gravitational and
turbophoretic drift terms, and interception is captured by shifting the deposition boundary.
Results show a radially varying deposition flux and the formation of an annular ring, as
observed in experiments. We study the effect of particle size on the peak location and the
deposition velocity. The plot of non-dimensional deposition velocity vs.\ particle relaxation
time is found to show the classical diffusion, impaction and inertial regimes, which are well
known for channel and pipe flow deposition.
\end{abstract}

\maketitle

\section{Introduction}
\label{sec:intro}

Deposition of small particles from a turbulent flow onto the walls that bound it is an old problem with a wide reach. It governs heat-exchanger fouling, the filtration and sampling of aerosols, contamination of ventilation ducts, drug delivery to the lungs and the erosion of
particle-laden components~\cite{Guha2008}. For the canonical wall-bounded geometries, the plane channel, the circular pipe and the rectangular duct, the picture is mature and deposition can be predicted with confidence.

The radial wall jet produced by an impinging jet is a canonical flow that has received
far less attention on the deposition side. It underlies impingement cooling, spray coating, aerosol-jet
printing and, most relevant here, inertial impactors and aerosol
samplers~\cite{Marple2004,Mitchell2003}.

As a canonical carrier flow, wall jets are well characterised. Glauert's self-similar solution set the framework~\cite{Glauert1956}.
The turbulent case was established by the radial-wall-jet measurements of Poreh, Tsuei and
Cermak~\cite{Poreh1967}, the wall shear stress of Phares, Smedley and
Flagan~\cite{Phares2000} and full turbulent simulation~\cite{Dairay2015}. That last study
carries no particles.

The mechanisms that carry a particle to the wall are well established. Whether a particle reaches the wall, and how fast, is decided in a thin near-wall layer where only a few mechanisms compete. Small particles cross the viscous sublayer by diffusion. An inertial particle cannot follow the fastest near-wall eddies, and inertial mechanisms take over. The leading one is \emph{turbophoresis}. The wall-normal velocity fluctuations weaken
towards the wall, and inertial particles drift down that gradient, accumulate in the buffer layer and deposit from there~\cite{Caporaloni1975,Reeks1983}. Reeks and Guha cast the drift in
closed form~\cite{Reeks1983,Guha1997}, and particle-tracking simulations show the same near-wall accumulation~\cite{McLaughlin1989}. Turbophoresis is what makes the deposition rate climb steeply with inertia, and the free-flight picture of Friedlander and Johnstone~\cite{Friedlander1957} accounts for the high-inertia branch.

Two further mechanisms grow in importance with particle size. \emph{Interception} is purely geometric: a real particle touches the wall once its centre comes within one particle radius of the surface, so the capture boundary moves outward by $a_p^{+}=a_p\utau/\nu$ in wall units.
For a larger particle that shift lifts the capture point clear of the thin, high-resistance layer at the wall, allowing deposition without much inertia. Gravitational settling adds a third contribution. Guha's unified Eulerian theory and later review hold finite-size interception, diffusion and turbophoresis in a single framework~\cite{Guha1997,Guha2008}. Small particles are therefore governed by diffusion and turbophoresis, while interception and gravity take over as the size grows.

All of that understanding was built in channels and pipes. this is not the case with deposition in the radial
wall jet.
The different mechanisms have been extensively studied in canonical wall-bounded flows, like plane channel and pipe.
For particle deposition in radial wall jets, the position is reversed. Almost all of the work sits at low Reynolds
number, where the flow stays laminar and deposition is diffusion controlled: the impinging-jet
cell used for colloidal deposition~\cite{Dabros1983,Yang1998,Adamczyk2001}, and the
inertial-impaction limit established by experiment and trajectory
calculation.\cite{Sethi1993,Feng2017}

At high Reynolds number, where the jet is turbulent, the deposition data are scarce. 
Burwash,
Finlay and Matida~\cite{Burwash2006} measured a \SI{5}{\micro\meter} aerosol depositing
from a confined turbulent impinging jet at $\Rey=10^{4}$ with nozzle-to-plate spacing $\HD=2$.
They found an \emph{annular} deposit with a depleted core, 
and a peak lying in the radial wall-jet region beyond the stagnation point.
Alatawi and Matida~\cite{Alatawi2012} later simulated the case with a Reynolds-averaged
simulation and a stochastic eddy-interaction model. The contrast with the canonical geometries
is the gap this work addresses: a well-studied deposition in streamwise homogeneous channel flow
on one side,
and a radially inhomogeneous wall jet whose near-wall inertial physics is almost unexplored at
turbulent Reynolds number on the other.

We study the self-similar region of that wall jet at the benchmark conditions, in the
\emph{Eulerian--Eulerian} framework, which treats the particle phase as a second fluid rather
than tracking individual trajectories. The formulation is \emph{semi-analytical}. The carrier
is not solved alongside the particles: it is reduced to analytical profiles fitted to a
Reynolds-averaged solution of the same jet, and only the particle transport equation is
integrated numerically. The approach descends from the two-fluid theory of
Young and Leeming~\cite{YoungLeeming1997} and the unified Eulerian theory of
Guha~\cite{Guha1997,Guha2008}. Restricting attention to the self-similar region holds the geometry and the carrier flow fixed, leaving the particle-phase physics as the only variable.

Four questions organise the study. Does the model reproduce the non-monotonic deposition
pattern, the annular ring, observed in experiment? How does the deposition pattern change
with particle size, an aspect not studied in the Burwash experiment? How do the results
compare with those available for canonical wall-bounded flows, so as to identify the effect
of radial inhomogeneity? And is the behaviour set by the jet or by the wall layer beneath
it? The same solver is run in a plane channel flow as an independent check on the numerics.

The paper is organised as follows. Section~\ref{sec:formulation} sets out the governing
equations for the carrier and dispersed phases and the drift and interception closures.
Section~\ref{sec:validation} establishes the
carrier field and the near-wall closures fitted to it. Section~\ref{sec:results} reports the
deposition results, the ring location and the radial deposition-velocity curve.

\begin{figure}[t]
	\centering
	\includegraphics[width=\columnwidth]{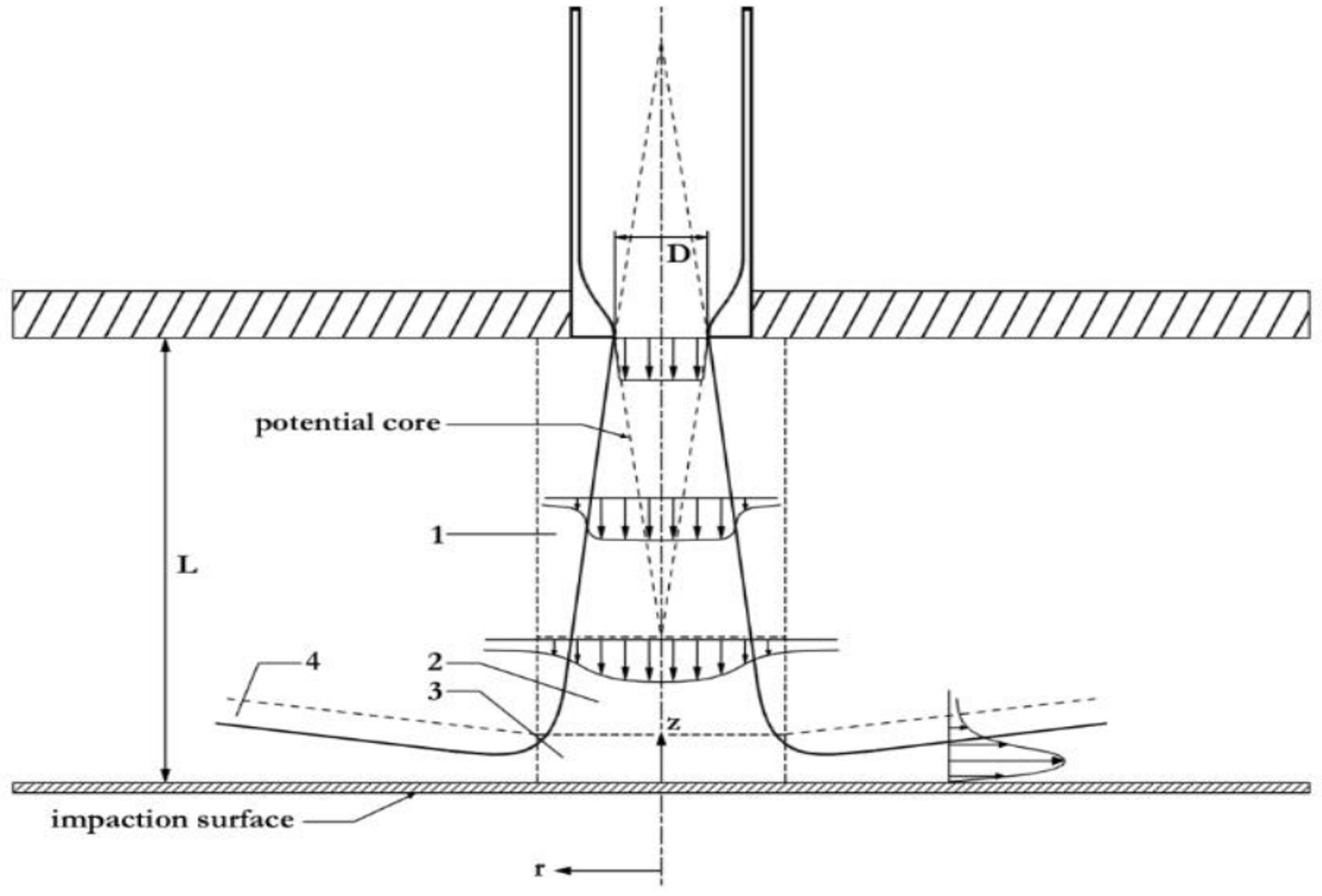}
	\caption{Anatomy of a confined impinging jet, from the benchmark experiment modelled
	here~\cite{Burwash2006}. A nozzle of diameter $D$ discharges through the confinement
	plate onto the impaction surface a distance $L$ below. The potential core closes inside
	the initial mixing zone~(1); the jet is then fully established~(2), is deflected at the
	surface~(3), and leaves as a \emph{radial wall jet}~(4), whose profile is drawn at the
	right. This work solves region~4 alone, over the window of Fig.~\ref{fig:geom}.}
	\label{fig:anatomy}
\end{figure}

\begin{figure}[!htbp]
	\centering
	\includegraphics[width=0.8\columnwidth]{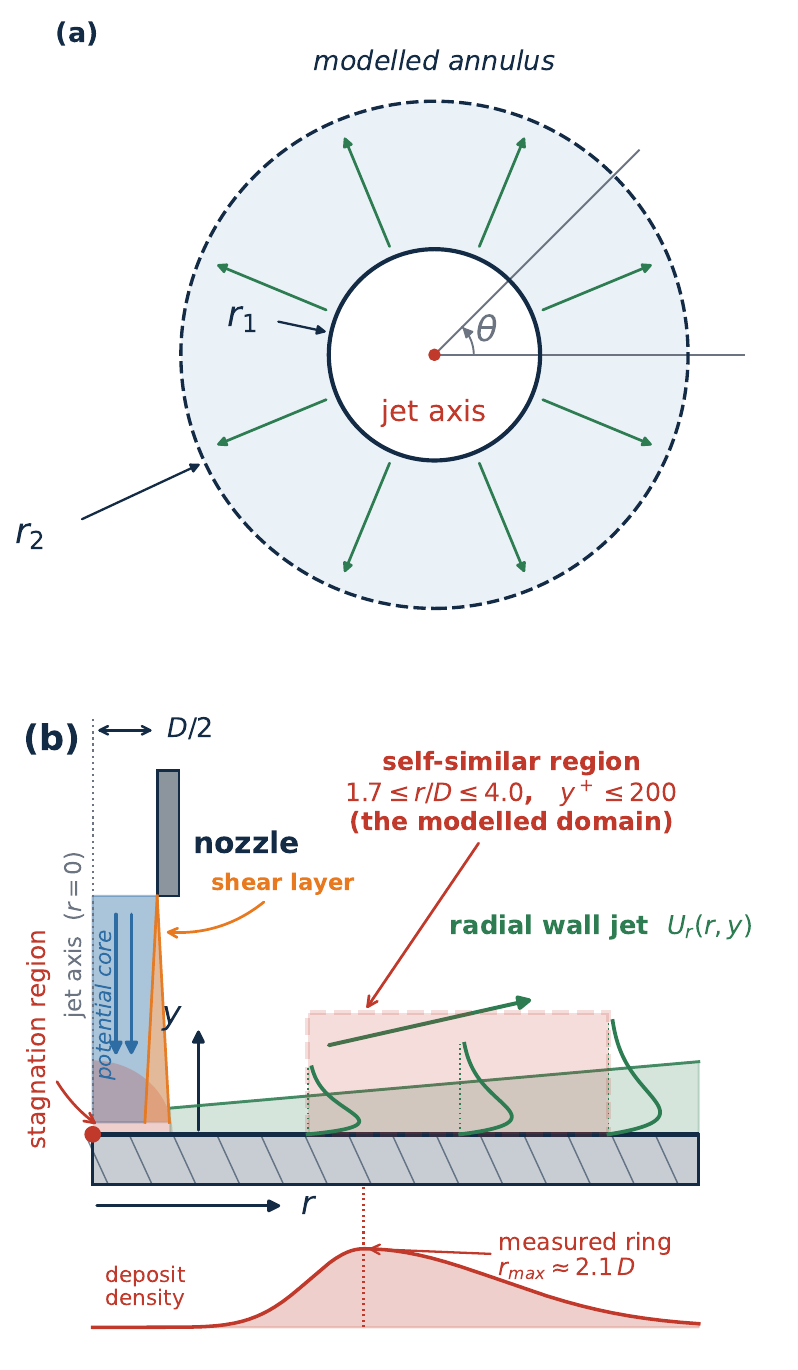}
	\caption{The flow and the modelled region. (a)~Plan view: the annulus between $r_1$
	and $r_2$, through which the mean flow is purely radial. (b)~Side view of the confined
	impinging jet ($\Rey=10^{4}$, $\HD=2$, $D=\SI{15}{\milli\meter}$). The shaded strip is the
	self-similar region, $1.7\le r/D\le4.0$ and $\yp\le200$, straddling the measured deposit
	peak at $r_{\max}\approx2.1\,D$. Wall-jet thickness exaggerated, radial scale true.}
	\label{fig:geom}
\end{figure}

\section{Mathematical Formulation}
\label{sec:formulation}

\subsection{Flow configuration and modelled domain}
\label{sec:config}

We model the confined round impinging jet of Burwash \textit{et
al.}~\cite{Burwash2006}. A jet of diameter $D=\SI{15}{\milli\meter}$ issues at
$\Rey=U_jD/\nu=10^{4}$ and strikes a flat plate at a nozzle-to-plate spacing $\HD=2$,
turning into a radially spreading wall jet. Cylindrical coordinates $(r,y)$ are used, with
$r$ the radial distance from the stagnation point and $y$ the wall-normal distance from the
plate, measured positive away from it. The mean field is taken as statistically steady and
axisymmetric, so that it depends on $r$ and $y$ alone.

The deposition equation is solved only on the self-similar region of the wall jet,
$r=25$--$\SI{60}{\milli\meter}$ ($1.7\le r/D\le4.0$) and $\yp\le200$, where
$\yp=y\,\utau(r)/\nu$. Figure~\ref{fig:anatomy} shows the impinging jet flow and identifies various regions in it. The flow leaves the
nozzle, spreads as a free jet, turns against the surface, and continues outward along
the plate as a radial wall jet. It is that wall jet, and only that wall jet, which is
solved here.
Figure~\ref{fig:geom} shows the same flow with the modelled window marked. Panel~(a)
shows the modelled region, the annulus between $r_1$ and $r_2$.
Panel~(b) places the annulus in the jet. The window excludes the stagnation and transition
zones and keeps the developed near-wall layer, and it straddles the measured deposition ring
at $r\approx2.1\,D$. The conditions imposed on its edges are set out in Sec.~\ref{sec:bc}.

\subsection{Carrier phase}
\label{sec:carrier}

The mean carrier flow is obtained from the incompressible Reynolds-averaged Navier--Stokes
equations, closed with a linear eddy-viscosity model. In the thin-shear-layer approximation
appropriate to a wall jet, continuity and radial momentum read
\begin{align}
\frac{1}{r}\frac{\partial (r\,U_r)}{\partial r}+\frac{\partial U_y}{\partial y} &= 0,
\label{eq:cont}\\[2pt]
U_r\frac{\partial U_r}{\partial r}+U_y\frac{\partial U_r}{\partial y}
&= \frac{\partial}{\partial y}\!\left[(\nu+\nu_t)\frac{\partial U_r}{\partial y}\right],
\label{eq:mom}
\end{align}
where $U_r$ and $U_y$ are the mean radial and wall-normal velocities, $\nu$ the kinematic
viscosity and $\nu_t$ the turbulent eddy viscosity. On the boundary-layer approximation the
pressure is everywhere uniform, so no radial gradient enters Eq.~\eqref{eq:mom}. This is
Glauert's radial wall-jet balance~\cite{Glauert1956}. The Reynolds shear stress follows the
Boussinesq hypothesis, $-\langle u_r' u_y'\rangle=\nu_t\,\partial U_r/\partial y$, with
$\nu_t$ supplied by a shear-stress-transport (SST) $k$--$\omega$ solution~\cite{Menter1994}
of the same impinging jet. The wall-normal normal stress $\langle v'^2\rangle(r,y)$, which
forces the turbophoretic drift of Sec.~\ref{sec:drift}, is taken from the same field.

In the self-similar region the radial velocity collapses under the local scales,
\begin{equation}
U_r(r,y)=U_{\max}(r)\,F(\eta),\qquad \eta=\frac{y}{\delta_{1/2}(r)},
\label{eq:selfsim}
\end{equation}
with $U_{\max}(r)$ the local off-wall velocity maximum and $\delta_{1/2}(r)$ the wall-jet
half-width. The friction velocity is
$\utau(r)=[\nu\,(\partial U_r/\partial y)|_{w}]^{1/2}$. Both $\utau$ and $U_{\max}$ decay as
power laws in $r$; the fitted exponents and the quality of the collapse are reported in
Sec.~\ref{sec:validation}.

\subsection{Particle transport equation}
\label{sec:dispersed}
\label{sec:parabolic}

The dispersed phase is described by a transport equation for the mean number concentration
$C(r,y)$. The aerosol is taken to be dilute and monodisperse. Particles neither collide with
one another nor alter the carrier turbulence, so the coupling runs one way, the two phases
are solved in sequence, and the concentration equation is linear in $C$. Its conservative
form is
\begin{equation}
\frac{1}{r}\frac{\partial}{\partial r}\Big(r\,U_r\,C\Big)
=\frac{\partial}{\partial y}
\left[\Deff(r,y)\,\frac{\partial C}{\partial y}+\Vdrift(r,y)\,C\right].
\label{eq:transport}
\end{equation}
The left-hand side is the aerosol carried outward by the jet. The right-hand side is what
crosses the layer towards the wall.

Equation~\eqref{eq:transport} carries no radial diffusion term. We drop it on the strength
of its size against the wall-normal term that is retained,
\begin{equation}
\frac{|\partial_r(\Deff\,\partial_r C)|}{|\partial_y(\Deff\,\partial_y C)|}
\sim\left(\frac{\ell_c}{L}\right)^{2},
\label{eq:parabolic}
\end{equation}
where $\ell_c$ is the developed thickness of the \emph{concentration} layer taken from the
solution and distinct from the momentum-layer thickness, and $L=r_2-r_1=\SI{35}{\milli\meter}$
is the radial extent of the domain. With $\ell_c^{+}=0.10$, that is
$\ell_c=\SI{2.9}{\micro\meter}$, the ratio is $(\ell_c/L)^{2}=6.9\times10^{-9}$. The
diffusive sublayer $\delta_c^{+}=\mathit{Sc}^{-1/3}$ is an order of magnitude smaller again,
so this is the conservative form of the estimate. Dropping the radial second derivative
makes $r$ time-like, so information travels outward only and no outlet condition is
required, provided $U_r>0$.

The equation is therefore marched outward in $r$ exactly as an unsteady equation marches in time.
One sign convention governs the drift throughout. Here $y$ is positive away from the wall
while $\Vdrift$ is positive \emph{towards} it, so the drift contributes $-\Vdrift C$ to the
wall-normal flux and therefore $+\Vdrift C$ inside the bracket of Eq.~\eqref{eq:transport}.

Turbulent transport of the particle phase is represented by a gradient-diffusion law, so the
turbulent flux is proportional to the mean concentration gradient. The effective wall-normal
diffusivity then superposes Brownian and turbulent contributions,
\begin{equation}
\Deff=D_B+\frac{\nu_t}{\Sct},\qquad \Sct=1,
\label{eq:Deff}
\end{equation}
where $\Sct$ is the turbulent Schmidt number. Setting $\Sct=1$ assigns the particle phase
the same turbulent diffusivity as the carrier. It is the tracer value and carries no
particle inertia. The Brownian
diffusivity follows the Stokes--Einstein--Cunningham relation
\begin{equation}
D_B=\frac{k_B T\,C_c}{3\pi\mu\,d_p},
\label{eq:DB}
\end{equation}
with $k_B$ Boltzmann's constant, $T$ the absolute temperature, $\mu$ the dynamic viscosity,
$d_p$ the particle diameter and $C_c$ the Cunningham slip correction. Under Stokes drag
with that correction, which is the small-Reynolds-number limit of the equation of motion
for a rigid sphere~\cite{MaxeyRiley1983}, the particle relaxation time is
\begin{equation}
\tau_p=\frac{\rho_p\,d_p^{2}\,C_c}{18\,\mu},
\label{eq:taup}
\end{equation}
with $\rho_p$ the particle density. The drag law holds only for particles small enough to
sit in that limit, and that sets the size range of the model.

\begin{figure*}[t]
\centering
\includegraphics[width=0.75\textwidth]{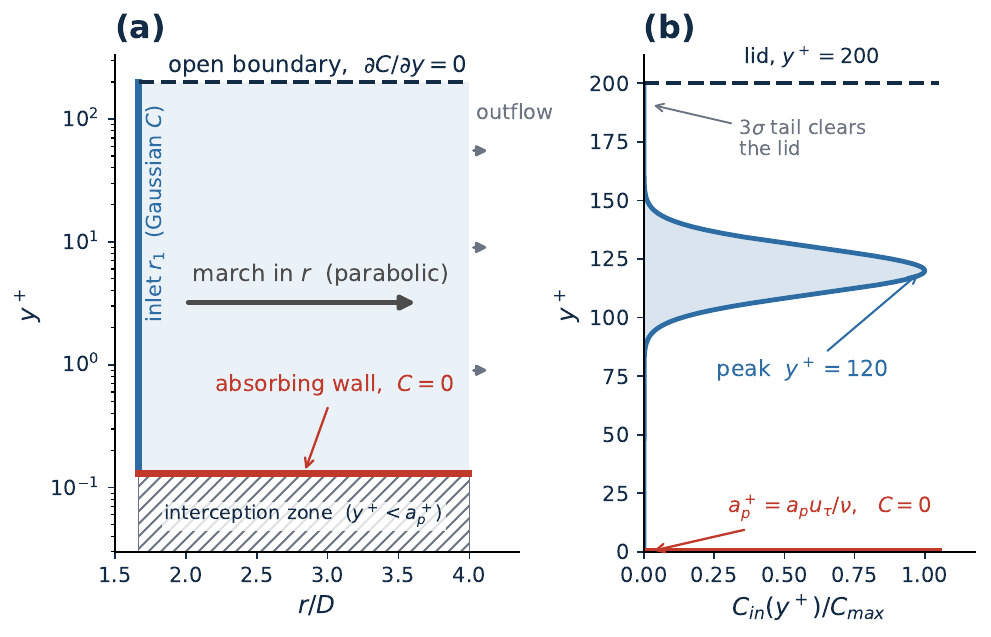}
\caption{ (a)~The $(r/D,\yp)$ domain and its boundaries: concentration prescribed at
the inlet $r_1$, zero gradient at the lid $\yp=200$, an absorbing wall ($C=0$) at the
interception plane $\yp=a_p^{+}$, and no condition at the outlet. (b)~The baseline inlet
profile, a Gaussian of width $\sigma=10$ centred at $\yp_c=120$, which touches neither
boundary.}
\label{fig:domain}
\end{figure*}

\subsection{Drift closures}
\label{sec:drift}

The wall-directed drift collects the two inertial mechanisms retained here,
\begin{equation}
\Vdrift=\Vtp+V_g .
\label{eq:vdrift}
\end{equation}

Gravity acts at the Stokes terminal velocity,
\begin{equation}
V_g=\tau_p\,g_\perp,
\label{eq:vg}
\end{equation}
with $g_\perp$ the component of gravitational acceleration normal to the plate. For the
downward-facing jet considered here $g_\perp$ points towards the wall.

Combining the diffusive and drift contributions, the wall-normal flux is
\begin{equation}
J_y=-\left(D_B+\frac{\nu_t}{\Sct}\right)\frac{\partial C}{\partial y}
-\utau\frac{\taup}{1+\taup}
\frac{\mathrm{d}\langle v'^2\rangle^{+}}{\mathrm{d}\yp}C
-\tau_p g_\perp C ,
\label{eq:tpflux}
\end{equation}
is positive away from the wall. Both $C$ and $J_y$ are mean
quantities. The first term is the gradient-diffusion closure of Eq.~\eqref{eq:Deff}, the
third is the settling flux $-V_g C$, and the second is the turbophoretic drift in the
closed form derived below, Eq.~\eqref{eq:vtp}.

This drift comes from averaging the wall-normal equation of motion for a heavy particle—subject to Stokes drag—over the turbulent flow field. This averaging process expresses the particle-phase flux as the divergence of the particle kinetic stress, $\nabla \cdot (\langle v_p'^2\rangle C)$~\cite{Reeks1983,Guha1997}. Expanding this divergence yields two distinct flux components: one proportional to the concentration gradient ($\partial C/\partial y$), which is traditionally modeled as a gradient-diffusion, and another proportional to the local concentration ($C$), which represents the turbophoretic drift itself. In the convention of Sec.~\ref{sec:dispersed}, this is expressed as
\begin{equation}
\Vtp=\tau_p\,\frac{\partial \langle v_p'^2\rangle}{\partial y}.
\label{eq:vtpgeneral}
\end{equation}
Because $\langle v_p'^2\rangle$ rises from zero at the wall to a maximum at $\ypk$ and then
decays, $\Vtp>0$, that is wall-directed, throughout the layer beneath $\ypk$.

Equation~\eqref{eq:vtpgeneral} contains the \emph{particle} variance. A heavy particle
cannot follow eddies that turn over faster than $\tau_p$, so it acquires only a fraction of
the fluid variance. Treating the fluid velocity along the particle path as exponentially
correlated in time with integral scale $T_L$~\cite{Hinze1975} gives
\begin{equation}
\langle v_p'^2\rangle=\Phi\,\langle v'^2\rangle,\qquad
\Phi=\frac{1}{1+\tau_p/T_L}.
\label{eq:tchen}
\end{equation}
We adopt the closure of Guha~\cite{Guha1997}, in which $\Phi$ is evaluated with
$\tau_p/T_L\to\taup$, so that it is independent of height and passes outside the
derivative,
\begin{equation}
\frac{\Vtp}{\utau}=\frac{\taup}{1+\taup}\,
\frac{\mathrm{d}\langle v'^2\rangle^{+}}{\mathrm{d}\yp},
\qquad \taup=\frac{\tau_p\utau^{2}}{\nu}.
\label{eq:vtp}
\end{equation}
This is the single turbophoresis model used throughout. Alternative forms in which $\Phi$
varies with height appear in the literature~\cite{Guha1997} and are not pursued here.

\subsection{Boundary conditions}
\label{sec:bc}

Figure~\ref{fig:domain} collects the four conditions. Panel~(a) is the solved domain with its
boundaries marked, and panel~(b) is the inlet profile drawn on the same $\yp$ axis.

At the wall the capture surface is a perfect sink. A particle that reaches it is retained,
with no rebound and no resuspension. Interception fixes where that surface lies: a particle
deposits when its centre comes within one particle radius $a_p=d_p/2$ of the plate, so the
absorbing plane is offset outward,
\begin{equation}
C\!\left(r,\,y=a_p\right)=0,\qquad a_p^{+}=\frac{a_p\,\utau}{\nu}.
\label{eq:intercept}
\end{equation}

One alternative wall rule is needed later, not as a competing model but as a limit. The
free-flight picture~\cite{Friedlander1957} lets a particle that comes within one stopping
distance of the wall coast onto it ballistically, which displaces the absorbing surface
further outward to
\begin{equation}
\yp=a_p^{+}+s^{+},\qquad s^{+}=\taup\,\sqrt{\langle v_p'^2\rangle^{+}} ,
\label{eq:splus}
\end{equation}
with the variance evaluated at the displaced plane. This lets the particle coast in
freely. A real particle must push the fluid out of the narrowing gap ahead of it, and that resistance grows as the gap closes. Leaving it out lets every particle that begins the coast arrive, so this rule over-predicts capture. It is used here only as an upper bound.

The lid carries a vanishing wall-normal concentration gradient at $\yp=200$, drawn dashed in
Fig.~\ref{fig:domain}. It sits far enough out that the inlet profile does not affect it. At $\yp=150$ the release of
Eq.~\eqref{eq:inlet} still holds $1.1\times10^{-2}$ of its peak value, and at $\yp=200$ it
has fallen to $1.3\times10^{-14}$. Moving the lid from $\yp=200$ to $\yp=250$ changes the
collection efficiency by \SI{0.1}{\percent}.

At the inlet the concentration profile $C(r_1,y)$ is prescribed. The baseline is a narrow
far-field Gaussian,
\begin{equation}
C(r_1,\yp)\;\propto\;
\exp\!\left[-\frac{(\yp-\yp_c)^{2}}{2\sigma^{2}}\right],
\label{eq:inlet}
\end{equation}
with $\yp_c=120$ and $\sigma=10$, as drawn in Fig.~\ref{fig:domain}(b). The physical
reference is a near-wall release, a zero-gradient profile representing aerosol already mixed
through the wall layer as the jet delivers it. The far-field Gaussian instead places the
aerosol at the outer edge of the layer, so that it must cross the whole near-wall region to
deposit, which is what makes it sensitive to the near-wall closure. The mean deposition
barely distinguishes the two, because turbulent mixing relaxes the wall-normal profile toward
a common shape within about one nozzle diameter. The outlet needs no condition at all.
Dropping radial diffusion makes the radial balance parabolic, so information travels outward
only.

\subsection{Output quantities}
\label{sec:outputs}

The local wall-normal deposition flux and the radial deposition rate are
\begin{equation}
\begin{gathered}
J_w(r)=\left[\Vdrift\,C\boldsymbol{+}\Deff\,\frac{\partial C}{\partial y}\right]_{y=a_p},\\[2pt]
q_{\mathrm{dep}}(r)=2\pi r\,J_w(r).
\end{gathered}
\label{eq:flux}
\end{equation}
The collection efficiency normalises the deposited mass by the injected mass flux
$\dot M_{\mathrm{in}}$,
\begin{equation}
\eta=\frac{1}{\dot M_{\mathrm{in}}}\int_{r_1}^{r_2} q_{\mathrm{dep}}(r)\,\mathrm{d}r .
\label{eq:eta}
\end{equation}
The deposition velocity and its wall-unit normalisation are
\begin{equation}
V_d(r)=\frac{J_w(r)}{C_b(r)},\qquad \Vdp=\frac{V_d}{\utau},
\label{eq:vdp}
\end{equation}
where $C_b(r)$ is the layer-average concentration,
\begin{equation}
C_b(r)=\frac{1}{\yp_{\mathrm{top}}-a_p^{+}}
\int_{a_p^{+}}^{\yp_{\mathrm{top}}} C(r,\yp)\,\mathrm{d}\yp .
\label{eq:cb}
\end{equation}
In a developed plane channel this differs from the velocity-weighted mixed mean by under one
per cent.

All remaining symbols are defined where they first appear.

\section{Carrier Flow and Near-Wall Closures}
\label{sec:validation}

The domain, grid and release are those of Sec.~\ref{sec:config}. This section establishes the
carrier field on the self-similar region.

\subsection{Flow-field Self-similarity validation}
\label{sec:flowval}

\begin{figure*}[t]
\centering
\includegraphics[width=0.8\textwidth]{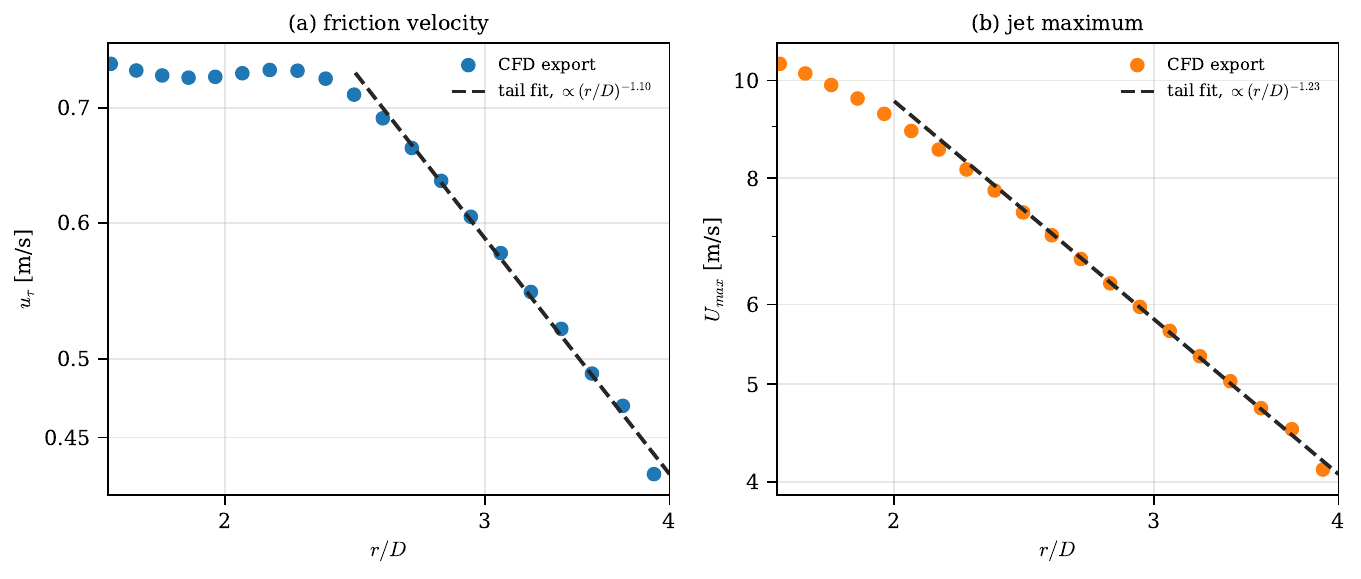}
\caption{Self-similar decay of the wall-jet velocity scales over the deposition domain, on logarithmic axes. Symbols are the carrier solution; the dashed line in each panel is a power law fitted to the decaying tail, with its exponent given in the legend.}
\label{fig:decay}
\end{figure*}

Before computing deposition we check that the carrier field is self-similar and study its near-wall structure (Table~\ref{tab:flowval}). Scaled by the local $U_{\max}(r)$ and $\delta_{1/2}(r)$, the radial-velocity profiles collapse over $r/D=1.7$--$4.0$ with a root-mean-square error of \SI{3.1}{\percent}, and the wall-adjacent region, the peak and half-velocity locations remain constant at $\yp(U_{\max})=22$ and $\yp_{1/2}=97$. The velocity scales decay outward, so the ratio $U_{\max}/\utau$ drifts slowly (Fig.~\ref{fig:decay}).

\begin{table}[!h]
\caption{Self-similar flow-field validation metrics over $r=25$--$\SI{60}{\milli\meter}$
($1.7$--$4.0\,D$), extracted from the SST $k$--$\omega$ carrier solution at $\Rey=10^{4}$,
$\HD=2$. Both decay exponents are fitted over the decaying tail, $r/D\ge2.45$.}
\label{tab:flowval}
\begin{ruledtabular}
\small
\setlength{\tabcolsep}{4pt}
\renewcommand{\arraystretch}{1.3}
\begin{tabular}{l l}
quantity & value\\
\colrule
friction-velocity decay        & $\utau\sim r^{-1.10}$\\
velocity-maximum decay          & $U_{\max}\sim r^{-1.23}$\\
location of velocity maximum     & $\yp(U_{\max})=22$\\
half-width location              & $\yp_{1/2}=97$\\
entrained flow rate, $r/D=1\!\to\!4$ & $145\!\to\!305$~\si{\liter\per\minute}\\
\end{tabular}
\end{ruledtabular}
\end{table}

We compare the extracted carrier flow against the radial-wall-jet measurements of Poreh, Tsuei and Cermak~\cite{Poreh1967}.

The velocity decay is close. Over the same tail our $U_{\max}\sim r^{-1.23}$ runs about \SI{12}{\percent} steeper than their $U_{\max}\propto r^{-1.1}$, and follows the self-similar form of Glauert's theory~\cite{Glauert1956}.

Although the friction velocity ($\utau$) diverges slightly near the impingement region, the decay region agrees well with the literature. Poreh \textit{et al.} found $\tau_w \propto r^{-2.3}$ (or $\utau \propto r^{-1.15}$), which closely matches our result of $\utau \sim r^{-1.10}$ over the tail portion.

The skin-friction coefficient grows with radius rather than remaining constant reflects our confined $\HD=2$ geometry and a computational domain situated closer to the impingement zone than Poreh's fully developed jet. This discrepancy is treated as a model-form uncertainty and directly impacts the $\utau$-dependent ring location analyzed in Sec.~\ref{sec:ring}.

Two findings from Poreh \textit{et al.} further justify our choice of closure. The wall friction is $10$--$40\,\%$ higher than in equivalent pipe flows, and a finite turbulent shear stress persists even at the velocity peak where the mean gradient is zero. Together, these features invalidate standard linear eddy-viscosity models.

The predicted carrier mean velocity ($U_{\max} \approx \SI{11}{\meter\per\second}$) and peak turbulent kinetic energy ($k \approx \SI{4}{\meter\squared\per\second\squared}$) match the configuration data from Burwash \textit{et al.}~\cite{Burwash2006}.

\subsection{The carrier field and the closures fitted to it}
\label{sec:closures}

The carrier flow is a shear-stress-transport (SST) $k$--$\omega$ solution~\cite{Menter1994} of the same impinging jet at the benchmark conditions of Burwash \textit{et al.}~\cite{Burwash2006} (jet velocity $U_j=\SI{10.5}{\meter\per\second}$). From it we extract the radial distributions of $\utau(r)$ and $U_{\max}(r)$ and the wall-normal profiles of
$U_r$ and $\langle v'^2\rangle$.

We fit analytical closures to that field and march the solver on the fits, which is what makes the formulation semi-analytical. Both the fits and the range over which they hold are given here, because the near-wall closure sets the deposition magnitude ahead of any particle-phase mechanism.

\begin{figure}[!htbp]
\centering
\includegraphics[width=0.85\columnwidth]{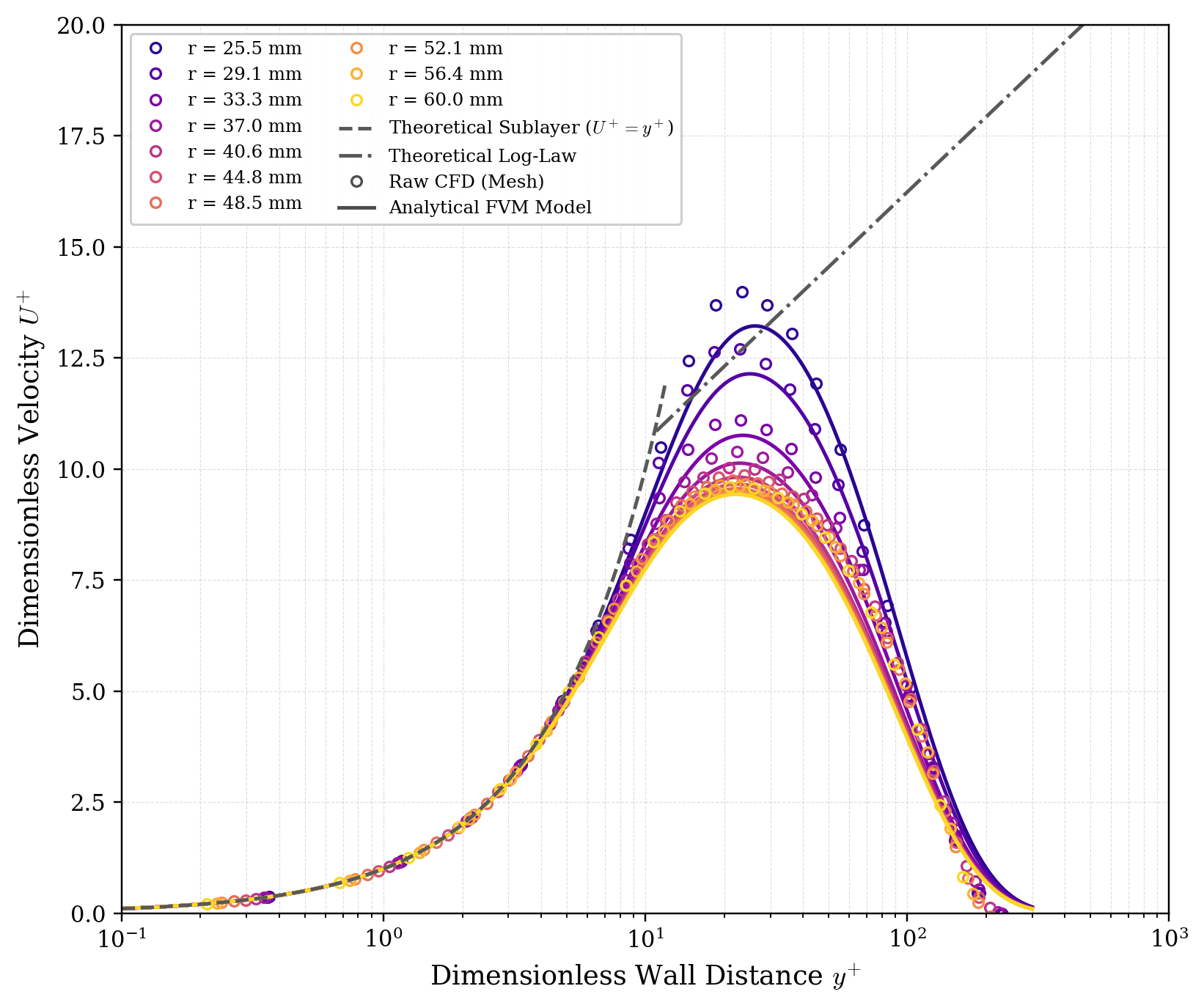}
\caption{Mean radial velocity in wall units at ten radial stations,
$r=25.5$--\SI{60}{\milli\meter} (open circles, the SST $k$--$\omega$ export; solid lines, Eqs.~\eqref{eq:Vrp}--\eqref{eq:VrpF}). Every station shows the same shape: a viscous sublayer, a maximum near $\yp\approx23$ and a decay toward the ambient. The fitted maximum sits a few wall units outboard of the export. Two reference lines are drawn: the viscous sublayer $u^{+}=\yp$, which the data follow to $\yp\approx5$, and the logarithmic law for a boundary layer.}
\label{fig:ur}
\end{figure}

\paragraph{Mean radial velocity.} Writing $V_r^{+}=U_r/\utau$ for the mean radial velocity
in wall units, a composite wall function blends the linear sublayer $u^{+}=\yp$ with a stretched-exponential outer profile,
\begin{equation}
V_r^{+}(\yp)=\Big[(\yp)^{-3}+F_{\mathrm{out}}^{-3}\Big]^{-1/3},
\label{eq:Vrp}
\end{equation}
with the outer solution
\begin{equation}
F_{\mathrm{out}}(\yp)=\frac{U_{\max}}{\utau}\,\frac{\gamma}{\beta}
\left(\frac{\alpha\yp}{\beta}\right)^{\gamma-1}
\exp\!\left[-\left(\frac{\alpha\yp}{\beta}\right)^{\gamma}\right],
\label{eq:VrpF}
\end{equation}
where $(\gamma,\alpha,\beta)=(1.353,\,0.011,\,0.739)$ are fitted to the mean-flow contour.
The two branches change places across the layer. Near the wall $F_{\mathrm{out}}$ grows only
as $(\yp)^{\gamma-1}$ and so stands well above $\yp$, and Eq.~\eqref{eq:Vrp} returns the
sublayer $V_r^{+}=\yp$; far from the wall $F_{\mathrm{out}}$ decays exponentially and the
composite follows it instead. The blending exponent, which fixes how sharply the one gives
way to the other, follows Churchill and Usagi~\cite{ChurchillUsagi1972}. Figure~\ref{fig:ur}
compares the fit with the extracted profiles at ten radial stations. It follows the off-wall maximum and the decay behind it. The fitted maximum sits a few wall units outboard of the export, because the blend lies below both branches wherever they are comparable; $F_{\mathrm{out}}$ on its own peaks at $\yp=(\beta/\alpha)[(\gamma-1)/\gamma]^{1/\gamma}=24.9$.

One feature of the mean profile bears on everything that follows. The velocity of Fig.~\ref{fig:ur} leaves the viscous sublayer $u^{+}=\yp$ near $\yp\approx5$, turns over at $\yp\approx23$ and decays toward the ambient. No logarithmic layer lies in between. The canonical $\Vdp$--$\taup$ correlations are anchored to an equilibrium wall layer with such a region, so none of them can be imported into this geometry unchanged.

\begin{figure}[t]
\centering
\includegraphics[width=0.85\columnwidth]{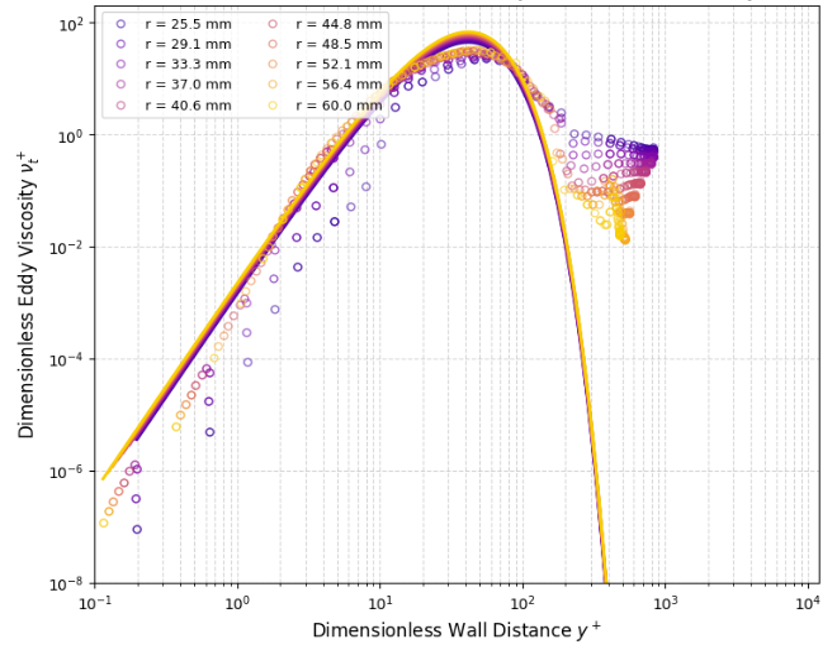}
\caption{Eddy viscosity $\nu_t^{+}$ at the same ten stations (open circles, the SST export; solid lines, Eq.~\eqref{eq:nut}). The closure rises with the near-wall exponent of the resolved field, but its amplitude is set by the outer scale.}
\label{fig:nut}
\end{figure}

\paragraph{Eddy viscosity.} The turbulent viscosity is fitted to the outer, self-similar scale of the $\mu_t$ contour. We define
\begin{equation}
\nu_t^{+}(r,\yp)=C_\nu\left(\frac{r}{D}\right)^{1/2}(\yp)^{3.65}\,e^{-0.1\,\yp},
\label{eq:nut}
\end{equation}
with $C_\nu=0.1225$. The power $(\yp)^{3.65}$ sets the near-wall growth and $e^{-0.1\yp}$ the outer decay. The closure is anchored to the outer, self-similar scale, so it follows the shape of the resolved $\nu_t^{+}$ while sitting above it through the near-wall layer and reaching its maximum nearer the wall than the CFD does (Fig.~\ref{fig:nut}).

\begin{figure}[t]
\centering
\includegraphics[width=0.8\columnwidth]{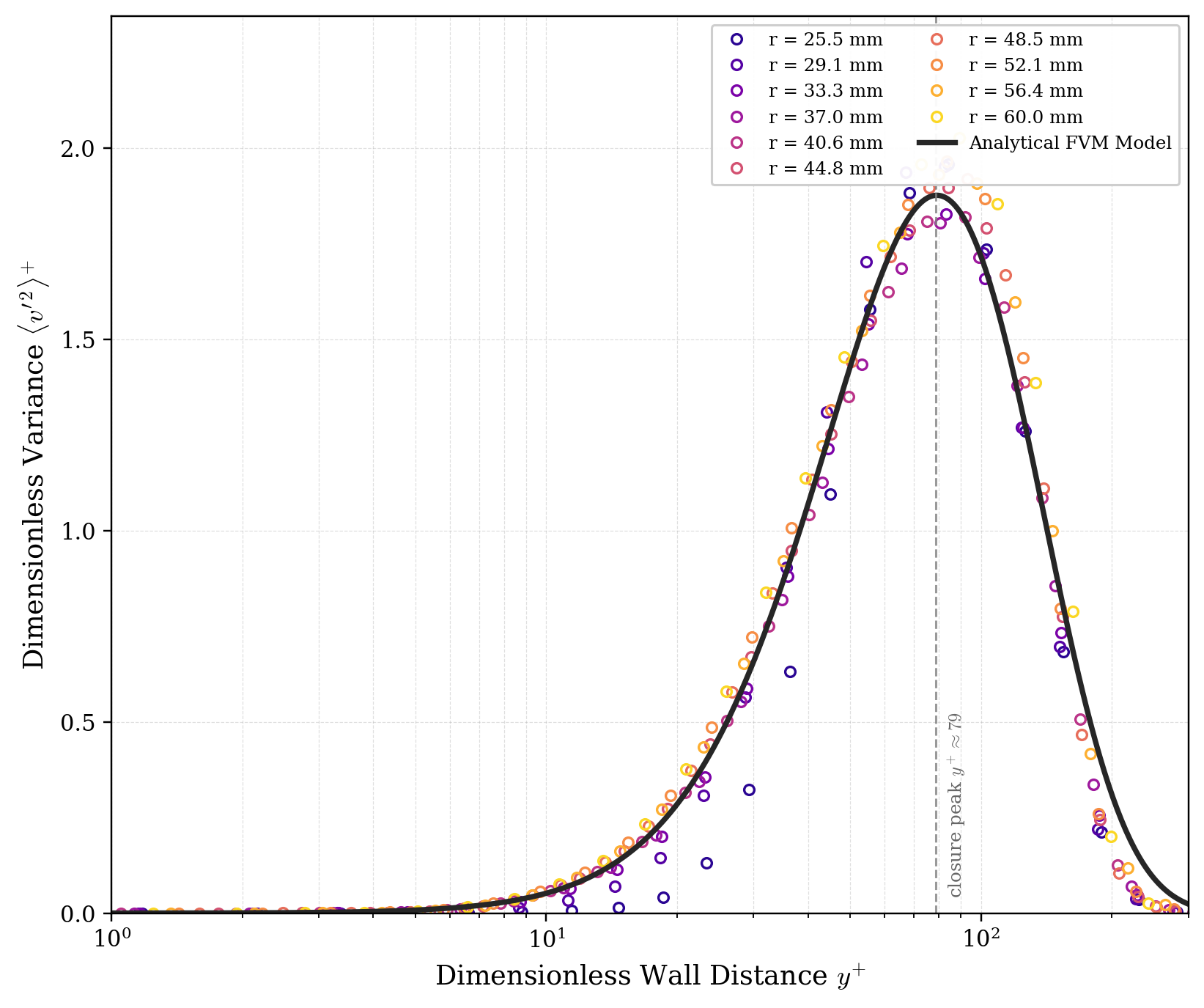}
\caption{Wall-normal velocity variance $\langle v'^2\rangle^{+}$ versus $\yp$ at the ten radial stations (open circles, raw CFD, recovered from the SST $k$ through the near-wall anisotropy split; solid line, Eq.~\eqref{eq:v2fit}). The closure tracks the data across the buffer layer, with its maximum at $\yp\approx79$ matching the raw peak near $\yp\approx80$ in both location and height.}
\label{fig:variance}
\end{figure}

\paragraph{Wall-normal variance.} The variance that drives the turbophoretic drift is fitted to the same raw field,
\begin{equation}
\langle v'^2\rangle^{+}(\yp)=A_v\,(\yp)^{3}\,e^{-0.0379\,\yp},
\qquad A_v=7.60\times10^{-5},
\label{eq:v2fit}
\end{equation}
which peaks at $\yp\approx79$ with height $\approx1.88$, matching the extracted variance in both location and magnitude (Fig.~\ref{fig:variance}). Below that maximum $\mathrm{d}\langle v'^2\rangle^{+}/ \mathrm{d}\yp>0$, so the drift of Eq.~\eqref{eq:vtp} is wall-directed throughout the buffer layer.

The exponent in Eq.~\eqref{eq:v2fit} requires comment. No-slip and continuity give
$v'\sim y^{2}$ and hence $\langle v'^2\rangle^{+}\sim(\yp)^{4}$ as $\yp\to0$~\cite{KimMoinMoser1987}. Equation~\eqref{eq:v2fit} does not reproduce that limit.
Its local logarithmic slope is $3-0.0379\,\yp$ exactly, which tends to $3$ at the wall and decreases outward, so the fit is cubic in the limit.
We chose the cubic because it follows the resolved field across the buffer layer, where the variance was measured. 

The direction of the resulting error is worth recording. A cubic variance has a larger near-wall gradient than a quartic one, so Eq.~\eqref{eq:v2fit} \emph{over}-estimates the turbophoretic drift close to the wall. The drift reported here is therefore an upper estimate: a fit respecting the
continuity limit would weaken it further.

\paragraph{Range of validity.} These forms hold over the resolved, self-similar range $\yp\sim2$--$200$. The imposed near-wall exponent $(\yp)^{3.65}$ in Eq.~\eqref{eq:nut} brackets both the CFD's own slope ($\sim\!4.8$ over $\yp=1$--$5$) and the cubic law $\nu_t^{+}=9\times10^{-4}(\yp)^{3}$, whose exponent follows from the near-wall behaviour of the fluctuations~\cite{KimMoinMoser1987} and whose amplitude is a DNS calibration. That DNS amplitude is quoted here only as a bracket on the exponent. The plane-channel check reported in Sec.~\ref{sec:curve} runs instead on the classical sublayer $(\yp/14.5)^{3}$ of Lin \textit{et al.}~\cite{Lin1953}, because that is the one the correlation it is tested against was built on. It is the amplitude, anchored to the outer scale and not to the near-wall asymptote, that produces the buffer-layer overshoot
noted above, over $\yp\sim1$--$15$.

Matching the resolved field is, in any case, not what fixes the deposition, because the deposition is not set there. A high-Schmidt-number aerosol is absorbed inside the concentration sublayer $\delta_c^{+}=\mathit{Sc}^{-1/3}\approx7\times10^{-3}$, three decades closer to
the wall than the first resolved CFD cell ($\yp\approx0.2$--$0.5$). No measurement reaches that layer, so every analytic closure, this one included, enters it as a blind inward extrapolation, and forms that disagree within the resolved range diverge further still once carried down to $\delta_c^{+}$. The deposition velocity follows from that sublayer divergence, and the resolved-range fit does not enter.

The functional forms, as distinct from their fitted constants, are standard. The
self-similar wall-jet profile with $U_{\max}\sim r^{-1.1}$
[Eqs.~\eqref{eq:Vrp}--\eqref{eq:VrpF}] is Glauert's~\cite{Glauert1956}, refined for the turbulent case by Poreh \textit{et al.}~\cite{Poreh1967}; the near-wall growth $\nu_t^{+}\sim(\yp)^{3}$--$(\yp)^{4}$ is the van~Driest damping limit~\cite{vanDriest1956}.

\section{Deposition Results}
\label{sec:results}

This section establishes two results. Section~\ref{sec:ring} locates the annular deposit and
Section~\ref{sec:curve} builds the radial deposition-velocity curve. Unless stated otherwise the anchor particle is the
\SI{5}{\micro\meter} aerosol of Burwash \textit{et al.}~\cite{Burwash2006}, for which
$\mathit{Sc}=2.90\times10^{6}$ and $\taup=2.27$.

\subsection{The annular deposit}
\label{sec:ring}

\begin{figure}[t]
\centering
\includegraphics[width=\columnwidth]{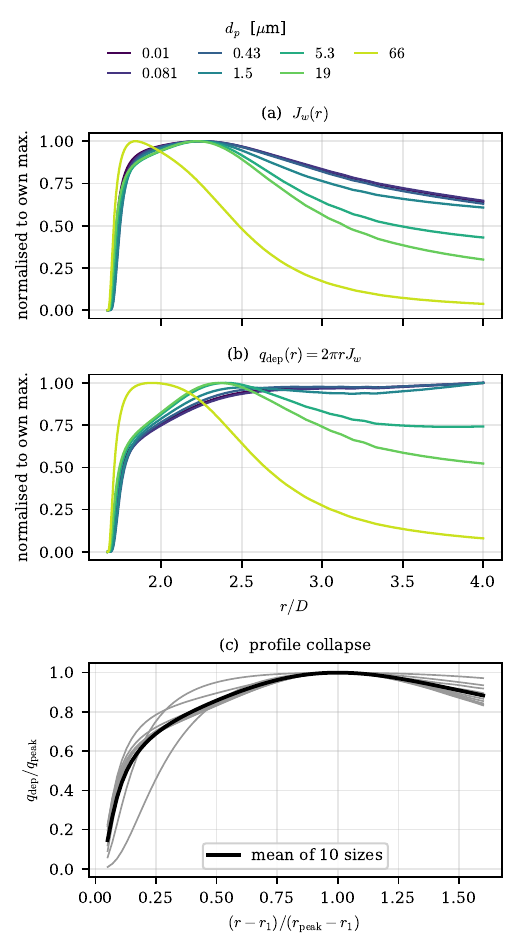}
\caption{Radial deposition profiles across particle size ($0.01$--\SI{66}{\micro\meter}), each
normalised to its own maximum. (a)~Flux per unit area $J_w(r)$, peaking near $2.24\,D$ and
barely moving below \SI{20}{\micro\meter}. (b)~Deposition rate $q_{\mathrm{dep}}=2\pi r\,J_w$,
whose peak sits outboard at $2.40\,D$ for the anchor and moves inward to $1.94\,D$ at
\SI{66}{\micro\meter}; below \SI{2}{\micro\meter} it still rises at $r_2$, so there is no
interior peak. (c)~The ten sizes with an interior peak, each normalised by its own peak,
collapse within \SI{5.7}{\percent} RMS (black: their mean).}%
\label{fig:ring}
\end{figure}

The computed deposit is annular, as the experiment found. The wall flux climbs from the
inlet, turns over inside the domain and decays outward (Fig.~\ref{fig:ring}a). That
interior maximum is the ring. The depleted core sits inboard of $r_1$ and is outside the
modelled window, so the figure shows the ring and not the hole at its centre. One caveat on
the inner flank: the inlet condition sets $J_w(r_1)=0$, so the first few millimetres carry
entry-region development. The flux maximum and the outward decay lie outside that entry
region and are unaffected by it.

The wall-normal flux per unit area $J_w(r)$ attains its maximum at $r=\SI{33.6}{\milli\meter}=2.24\,D$.
The flux maximum is nearly independent of particle size from $0.01$ to
\SI{20}{\micro\meter}, moving by under \SI{1.3}{\percent} across those three decades. Beyond
\SI{20}{\micro\meter} it migrates inward, reaching $1.8\,D$ at \SI{100}{\micro\meter}, as
inertia starts to decide where particles arrive. Over the measurement range, the ring location is determined by the carrier flow rather than particle inertia; it corresponds to the radial station where wall shear and near-wall diffusivity combine to maximise the wall flux.

Being set by the carrier, the ring location also inherits the carrier's radial uncertainty.
The ring forms at $2.24\,D$, inboard of $r/D\approx2.45$ where $\utau$ begins its self-similar
decay (Fig.~\ref{fig:decay}), so it is set by the recovering flow rather than by the
self-similar tail. The agreement should
therefore be read as conditional on the RANS carrier, and not as a closure-independent
prediction, and a definitive ring position awaits a carrier whose $\utau(r)$ matches measurement or DNS.

\begin{figure*}[t]
	\centering
	\includegraphics[width=0.85\textwidth]{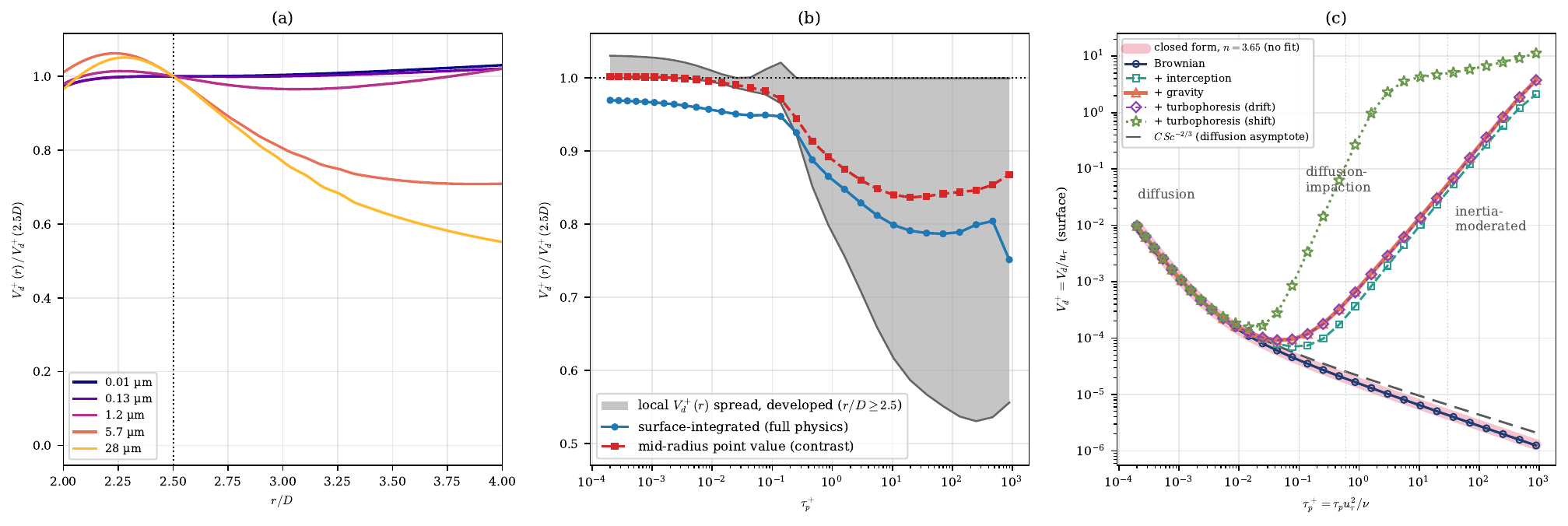}
	\caption{Radial deposition-velocity curve $\Vdp(\taup)$, $d_p=0.01$--\SI{100}{\micro\meter}.
	(a)~Radial decay of $\Vdp(r)$, each size normalised by its own value at $r/D=2.5$. Sizes up
	to \SI{1.2}{\micro\meter} hold their value; \SI{5.7}{} and \SI{28}{\micro\meter} lose
	\SI{29}{} and \SI{45}{\percent} by $r/D=4$. (b)~The same normalisation against
	$\taup$. The band spans the local $\Vdp(r)$ over $r/D\ge2.5$, blue the surface-integrated
	value, red the mid-radius value. It is closed on the diffusion branch and opens to a factor
	of $1.88$ on the inertial branch. (c)~Surface-integrated $\Vdp$, with the transport terms
	switched on one at a time; dashed, the $\mathit{Sc}^{-2/3}$ asymptote.
	The highlighted band is Eq.~\eqref{eq:Kn} at the closure's own exponent $n=3.65$,
	with no fitted constant.}%
	\label{fig:vdpcurve}
\end{figure*}

The radial deposition \emph{rate}
$q_{\mathrm{dep}}=2\pi r\,J_w$, which carries the extra geometric weighting, peaks further
out at $2.40\,D$ (Fig.~\ref{fig:ring}b). The measured ring radius is $r_{\max}\approx2.1\,D$. The flux maximum
therefore agrees to within \SI{7}{\percent} and the rate maximum to within
\SI{15}{\percent}. Burwash \textit{et al.} measured a deposit density, so the flux
maximum is the correct quantity to compare. The rate maximum is quoted as well, because the
choice of quantity changes the level of agreement.

The rate $q_{\mathrm{dep}}$ has an interior peak for 10 of the 23 sizes swept, all of them above \SI{2}{\micro\meter}. For the finer sizes the rate still rises at $r_2$, so their apparent maximum is the edge of the domain and is reported as no peak at all. Where a peak does form, its radius moves with particle size and with the inlet profile. The $2\pi r$ weighting pushes it outward and the decaying wall flux pulls it in.

The peak \emph{location} moves, but the deposit \emph{shape} does not. Normalise each profile
by its own peak and plot it against $(r-r_1)/(r_{\mathrm{peak}}-r_1)$, and the ten collapse
onto one curve within \SI{5.7}{\percent} RMS (Fig.~\ref{fig:ring}c). The deposit is
therefore described by its peak radius alone. Nothing else about the profile depends on the
particle.

\subsection{The radial deposition-velocity curve}
\label{sec:curve}

Deposition in pipes and channels is organised by one curve, the non-dimensional
deposition velocity $\Vdp=V_d/\utau$ against the particle relaxation time
$\taup=\tau_p\utau^{2}/\nu$. Liu and Agarwal established it in a vertical
pipe~\cite{Liu1974}, and later measurements have confirmed
it~\cite{Papavergos1984,Sippola2004}. The curve is strongly non-monotone, and it has three
distinguished regimes.
This section asks whether that curve survives in a flow whose $\utau$ varies with
radius. Sweeping the particle size over $d_p=0.01$--\SI{100}{\micro\meter} builds the radial
counterpart, Fig.~\ref{fig:vdpcurve}.

Because $\utau$ decays with radius, one particle size does not sit at one point on that
curve. Panel~(a) follows the spread outward, each size normalised at $r/D=2.5$. Particles up to
\SI{1.2}{\micro\meter} keep their value, gaining \SI{2}{} to \SI{3}{\percent} by $r/D=4$. The
\SI{5.7}{\micro\meter} size loses \SI{29}{\percent} over the same stretch.
The \SI{28}{\micro\meter} size loses \SI{45}{\percent}. Coarse particles feel the decay of
$\utau$. Fine ones do not. Their deposition is set by Brownian diffusion, which carries no
$\utau$.

Two features distinguish the radial curve from its canonical counterpart.

First, it is a \emph{band} rather than a line. Panel~(b) shows how wide, each size normalised
by its own value at $r/D=2.5$ as in panel~(a). The grey band spans the local
$\Vdp(r)$ over the developed region, which a single symbol would hide. The band is closed on
the diffusion branch and opens to a factor of $1.88$ on the inertial branch. The blue points integrate each size over the whole surface. The red points take the
mid-radius value instead. Both sit inside the band and close together, so the flow sets the
width and the averaging does not.

Panel~(c) holds the curve those blue points belong to. Each curve switches on one more transport term.
The lowest is Brownian diffusion by itself. The envelope is $V$-shaped. Its floor
lies at $\taup=0.04$, that is $d_p=\SI{0.62}{\micro\meter}$, where
$\Vdp=9.18\times10^{-5}$. The floor is broad, and $\Vdp$ moves by under \SI{1}{\percent}
between \SI{0.55}{} and \SI{0.62}{\micro\meter}. A diffusion branch falls to it from the
left. An inertial branch climbs away from it to $\Vdp=3.77$ at $\taup=881$.

All three regimes of the canonical curve are there, and the panel marks
them. At small $\taup$ the \emph{diffusion} regime carries sub-micron particles across the
viscous sublayer by Brownian and turbulent diffusion. A steep \emph{diffusion--impaction}
regime follows, in which $\Vdp$ climbs by three to four orders of magnitude as inertia grows.
An \emph{inertia-moderated} regime closes the curve at large $\taup$, where $\Vdp$ saturates
and then falls slowly. The floor between the diffusive fall and the inertial rise is the
minimum at which a particle is already too large for diffusion and still too small for strong
inertia. Greenfield found the same minimum in rain washout~\cite{Greenfield1957}, and the
scavenging literature has called it the \emph{Greenfield gap} since.

The radial inhomogeneity does not change that overall picture. The friction velocity that
non-dimensionalises both axes falls by a factor of $1.68$ between $r_1$ and $r_2$, and
$\taup$ with it by $2.81$, yet the curve keeps the shape measured in pipes and channels.
Radial variation widens it into the band of panel~(b) rather than altering its form. In
shape, then, the wall jet deposits as a channel does.

Second, the diffusion branch of panel~(c) obeys a derived scaling, derived in full in
Appendix~\ref{app:diffusion},
\begin{equation}
\Vdp=K_n\,a_\nu^{1/n}\,\mathit{Sc}^{-(n-1)/n},\qquad K_n=\frac{n}{\pi}\sin\frac{\pi}{n},
\label{eq:Kn}
\end{equation}
where $a_\nu$ and $n$ are the coefficient and exponent of the near-wall closure written
as $\nu_t^{+}\sim a_\nu(\yp)^{n}$, so the exponent of $\mathit{Sc}$ is set entirely by $n$. For the
physical near-wall limit $n=3$, from continuity and van~Driest damping, this gives the
classical $\mathit{Sc}^{-2/3}$. Run in a plane channel on that closure, the same solver
confirms it directly, returning $\mathit{Sc}^{-0.67}$, within \SI{0.1}{\percent}.

The wall-jet closure instead carries the over-steep exponent $n=3.65$ and correspondingly
returns $\mathit{Sc}^{-0.73}$, which the solver reproduces, as does Eq.~\eqref{eq:Kn}
at that exponent, to \SI{1.7}{\percent} and with nothing fitted. This is an artefact of
anchoring the fit to the outer peak instead of the near-wall asymptote
(Sec.~\ref{sec:closures}).

Finally, the minimum sits where the interception reach overtakes the layer it has to cross.
With the mid-radius $\utau$ used throughout this section, $a_p^{+}$ equals
$\delta_c^{+}=\mathit{Sc}^{-1/3}$ at $d_p=\SI{0.58}{\micro\meter}$, within \SI{7}{\percent}
of the minimum.
\section{Conclusions}
\label{sec:conclusions}

In this paper, we develop a semi-analytical Eulerian--Eulerian model for aerosol deposition under a turbulent radial wall jet. The carrier field comes from the analytical profiles fitted to Reynolds-averaged solution of the impinging jet for mean radial velocity and turbulent viscosity. The concentration transport equation for particle phase is parabolic in radial direction and it marches outward through the self-similar part of the radial wall jet. The drift includes turbophoresis and gravitational settling. the wall is a perfect sink, which is shifted by a distance equal to one particle radius from the surface ($y=0$) to model the interception.

The deposition model predicts a non-monotonic deposition that is qualitatively similar to the
annular deposition observed in experiments. Change in particle size does not significantly
affect peak location for particles smaller than $20\,\mu\mathrm{m}$. The deposition velocity
is also a function of radial distance. As particle size increases, the variation in the radial
direction becomes more pronounced. Integrating the flux over the annular region yields a
V-shaped curve with a decreasing deposition branch and an increasing inertial branch. This is
similar to the well-known channel flow result. The deposition branch is found to follow the
diffusion scaling $V_d^+ \propto \mathrm{Sc}^{-(n-1)/n}$, where $n$ is the power-law exponent
for turbulent viscosity in the near-wall region. Overall, the current deposition model brings
out qualitative similarities with established channel flow results, while bringing out the
differences due to radial inhomogeneity.

\section*{Data availability}
The solver configuration, the near-wall closure constants and the post-processing scripts
that generate the reported figures and tables are available from the corresponding author on
reasonable request.

\FloatBarrier   
\emergencystretch=3em
\bibliography{references}
\clearpage
\appendix

\section{Closed-form solution for the diffusion branch}
\label{app:diffusion}

Equation~\eqref{eq:Kn} is derived here. It is what makes the diffusion branch a prediction
rather than a fit: the Schmidt-number exponent follows from the near-wall closure alone.

On this branch the particle is small, so its wall-unit relaxation time $\taup$ tends to zero.
Turbophoresis, Eq.~\eqref{eq:vtp}, carries the factor $\taup/(1+\taup)$, and the settling
velocity $V_g=\tau_p g_\perp$ of Eq.~\eqref{eq:vg} is proportional to the dimensional
relaxation time $\tau_p$; both vanish, as does the interception offset
$a_p^{+}=a_p\utau/\nu$ of Eq.~\eqref{eq:intercept}, in which $a_p$ is the particle radius,
$\utau$ the friction velocity and $\nu$ the kinematic viscosity. The wall is therefore placed
at $\yp=0$ and treated as a perfect sink, so the mean concentration $C$ vanishes there.
Deposition is then settled inside a layer thin enough for the wall-normal flux $J_w$ to be
independent of the wall distance $y$, which Eq.~\eqref{eq:parabolic} licenses through
$(\ell_c/L)^{2}=6.9\times10^{-9}$.

Only the diffusive part of Eq.~\eqref{eq:flux} survives. Writing $\yp=y\,\utau/\nu$,
\begin{equation}
\begin{gathered}
J_w=\Deff\,\frac{\partial C}{\partial y},
\qquad
\frac{\partial C}{\partial \yp}=\frac{J_w}{\utau\,D_{\mathrm{eff}}^{+}},\\[3pt]
D_{\mathrm{eff}}^{+}\equiv\frac{\Deff}{\nu}=\frac{1}{\mathit{Sc}}+a_\nu\,(\yp)^{n},
\end{gathered}
\label{eq:app_flux}
\end{equation}
where the second line is Eq.~\eqref{eq:Deff} divided by $\nu$ at the tracer value $\Sct=1$,
with $\mathit{Sc}=\nu/D_B$ the particle Schmidt number built on the Brownian diffusivity
$D_B$ of Eq.~\eqref{eq:DB}, and $\nu_t^{+}=a_\nu(\yp)^{n}$ the near-wall closure of
coefficient $a_\nu$ and exponent $n>1$.

Integrating outward from the wall to the edge of the layer, where $C$ reaches the
layer-average $C_b$ of Eq.~\eqref{eq:cb}, and using $V_d=J_w/C_b$ with $\Vdp=V_d/\utau$ from
Eq.~\eqref{eq:vdp},
\begin{equation}
\frac{1}{\Vdp}=\int_{0}^{\infty}
\frac{\mathrm{d}\yp}{\dfrac{1}{\mathit{Sc}}+a_\nu\,(\yp)^{n}} .
\label{eq:app_resistance}
\end{equation}

The inverse deposition velocity is the resistance of the layer, the Brownian and turbulent
diffusivities acting in parallel at every height.

The substitution $\zeta=(a_\nu\mathit{Sc})^{1/n}\yp$ factorises the denominator into
$(1+\zeta^{n})/\mathit{Sc}$ and carries $\mathit{Sc}$ and $a_\nu$ outside the integral,
\begin{equation}
\begin{gathered}
\frac{1}{\Vdp}=\mathit{Sc}^{\,(n-1)/n}\,a_\nu^{-1/n}\,I_n ,\\[3pt]
I_n\equiv\int_{0}^{\infty}\frac{\mathrm{d}\zeta}{1+\zeta^{n}}
=\frac{\pi}{n\,\sin(\pi/n)} ,
\end{gathered}
\label{eq:app_In}
\end{equation}
the last step standard for $n>1$. Inverting,
\begin{equation}
\Vdp=K_n\,a_\nu^{1/n}\,\mathit{Sc}^{-(n-1)/n},
\qquad
K_n=\frac{1}{I_n}=\frac{n}{\pi}\sin\frac{\pi}{n},
\label{eq:app_result}
\end{equation}
which is Eq.~\eqref{eq:Kn}.

The exponent $-(n-1)/n$ is therefore set by $n$ alone; $a_\nu$ moves the magnitude of $\Vdp$
but not its slope against $\mathit{Sc}$. The physical limit $n=3$ gives $K_3=0.827$ and the
classical $\mathit{Sc}^{-2/3}$, while the closure of Eq.~\eqref{eq:nut} carries $n=3.65$ and
returns $-0.726$ (Table~\ref{tab:Kn}). The power law is also needed only very close to the
wall, since the integrand of Eq.~\eqref{eq:app_resistance} collapses beyond
$\yp=(a_\nu\mathit{Sc})^{-1/n}$. For the \SI{5}{\micro\meter} anchor particle, at
$\mathit{Sc}=2.90\times10^{6}$, that depth is $\yp=0.027$ for the wall-jet closure at
$r/D=2.5$ and $\yp=0.073$ for the cubic law $\nu_t^{+}=9\times10^{-4}(\yp)^{3}$.

\begin{table}[h]
\caption{The constant $K_n$ and the Schmidt-number exponent of Eq.~\eqref{eq:app_result}.}
\label{tab:Kn}
\begin{ruledtabular}
\begin{tabular}{c c c}
$n$ & $K_n=(n/\pi)\sin(\pi/n)$ & exponent of $\mathit{Sc}$ \\
\colrule
$3$    & $0.827$ & $-0.667$ \\
$3.65$ & $0.881$ & $-0.726$ \\
$4$    & $0.900$ & $-0.750$ \\
\end{tabular}
\end{ruledtabular}
\end{table}

\end{document}